\documentclass[a4paper,10pt]{article}
\usepackage{amsmath}
\usepackage{hyperref}
\usepackage{graphicx}
\def\be{\begin{equation}}
\def\bal{\begin{align}}
\def\eal{\end{align}}
\def\ee{\end{equation}}
\title{Surface Integrals in Parametrized Gauge Theories}
\author{Vladimir O. Soloviev}

\begin{document}

\maketitle

\begin{abstract}
%The Poisson brackets modified to care for surface integrals are used to prove path independence of the Hamiltonian evolution in  parametrized gauge theories. Previously it has been shown that these brackets exactly fulfil the Jacobi identity and here it is demonstrated that algebra of Hamiltonians is closed under standard boundary conditions.
%We study the algebras of Hamiltonians in the parametrized field theories using Poisson brackets modified to account for boundary contributions.  We establish closure of their  algebra, which ensures path independence of Hamiltonian evolution.%, i.e., independence from the choice of intermediate family of spacelike hypersurfaces.
%Previously, this result had been established ignoring boundary contributions. As the boundary conditions for closure of the algebra we consider convergence of the Lagrangian density integral.
%\\
%Мы рассматриваем алгебры гамильтонианов параметризованных теорий поля на основе  модифицированных поверхностными членами скобок Пуассона~\cite{SolI,Bering}. Для этих скобок точно выполняется тождество Якоби.  Доказано замыкание алгебры, что означает независимость эволюции от выбора пути, то есть, от промежуточного семейства пространственноподобных гиперповерхностей. %Ранее подобный результат был получен только без учета вкладов поверхностных интегралов по границе~\cite{Teit}.
%Достаточным граничным условием замыкания алгебры является сходимость интеграла от лагранжевой плотности по бесконечному асимптотически плоскому пространству.% или обращение в ноль нормальной компоненты вектора сдвига в случае конечной области.
%\\
We consider algebra of Hamiltonians in parametrized gauge field theories based on Poisson brackets modified by surface terms.%~\cite{SolI,Bering}.
 The Jacobi identity holds exactly for these brackets. Closure of the algebra is demonstrated, which implies that the evolution is independent of the choice of path, that is, of the intermediate family of spacelike hypersurfaces. Previously, a similar result has been obtained only without taking into account contributions from surface integrals.%~\cite{Kuchar1972,Teit}. %over the boundary
  Sufficient boundary con\-di\-tions for closure of the algebra are finitness of the integral of  Lagrangian density.   %the infinite
%asymptotically flat space.
All calculations are given in detail.
%For a finite domain it is enough to require that the normal component of the shift vector be zero.
\end{abstract}

\section{Introduction}
 %Релятивистски инвариантный гамильтонов формализм теорий поля был развит в классических работах Дирака~\cite{Dirac}, искавшего новые подходы к квантованию. Этот подход опирался на  методы гамильтоновой механики для систем со связями, также разработанные Дираком~\cite{Dirac1950}. При распространении этих методов на релятивистские теории поля потребовалось дополнить полевые переменные новыми геометрическими переменными, описывающими вложения пространственноподобных гиперповерхностей в пространство-время. К этим переменным вводятся сопряженные им канонические импульсы. Тогда в формализме появляются 4 первичные связи первого рода и 4 произвольных множителя Лагранжа. %Геометрический смысл этих множителей прояснился несколько позднее
% При распространении подхода на общую теорию относительности (ОТО), также начатого Дираком~\cite{DiracGRG} и продолженного Арновиттом, Дезером и Мизнером (АДМ)~\cite{ADM} для множителей Лагранжа были приняты названия функции смещения и вектора сдвига.

 The relativistically invariant Hamiltonian formalism of field theories was developed by Dirac in his seminal works~\cite{Dirac}, when he sought new approaches to the quantization of field theory. This formalism incorporated  methods of Hamiltonian mechanics for constrained systems also developed by Dirac~\cite{Dirac1950}. To extend these methods on the general relativistic  theories, the field variables had to be accompanied by new geometric variables. In General Relativity (GR) these variables are the metric tensor components whereas in parametrized field theories they are functions  describing  embeddings of spacelike hypersurfaces into spacetime. Canonical momenta conjugate to these embedding variables are to be introduced as well. Consequently, the formalism involves four primary first class constraints and four arbitrary Lagrange multipliers. The geometric meaning of these multipliers becomes clear  later, when the approach has been extended to GR.

 %Первые работы по построению гамильтонова формализма ОТО были также выполнены Дираком~\cite{DiracGRG},  затем формализм был детально разработан Арновиттом, Дезером и Мизнером (АДМ)~\cite{ADM}.  АДМ предложили  для  множителей Лагранжа названия функции смещения и вектора сдвига.
 %Коэффициенты алгебры связей, генерирующих преобразования гиперповерхности состояния при эволюции, соответствующие общекоординатной инвариантности в пространстве-времени также были впервые вычислены Дираком~\cite{Dirac_algebra}.

 %В работах Кухаржа~\cite{Kuchar1972} и Тейтельбойма~\cite{Teit} отмечалось, что алгебра связей обеспечивает независимость эволюции  от промежуточного выбора семейства гиперповерхностей.

 The first attempts to construct the Hamiltonian formulation of GR were also made by Dirac~\cite{DiracGRG}. Later the formalism was developed in  detail by Arnowitt, Deser, and Misner (ADM)~\cite{ADM}, who introduced  terminology lapse function and shift vector for the corresponding Lagrange multipliers. The structure functions of the constraint algebra, which generates deformations of the hypersurface %representing the state 
 during the evolution and encodes spacetime general covariance, were also first calculated by Dirac~\cite{Dirac1951}.
 Kucha\u{r}~\cite{Kuchar1972} and Teitelboim~\cite{Teit} demonstrated that precisely these structure functions are necessary and sufficient for the evolution of a field state to be independent of the intermediate choice of a family of hypersurfaces.
Important works on parametrized field theories appeared also later~\cite{Torre,Andrade}.
%В цитированных работах  использовался аппарат дельта-функций~\cite{DiracI}, подразумевающий, что основные функции бесконечно быстро убывают на границе   и при интегрировании их производных по частям  не возникает никаких поверхностных интегралов.
%При таком быстром убывании полей на бесконечности переход от скобок Пуассона между локальными функциями к скобкам для локальных функционалов хорошо известен и использует так называемые вариационные производные,  иначе называемые эйлеровыми операторами нулевого порядка~\cite{Olver}.

%Однако для безмассовых полей, таких как ОТО, электродинамика и теория Янга-Миллса, характерно медленное убывание на бесконечности, приводящее к появлению ненулевых поверхностных интегралов. В связи с этим %оказывается недостаточным доказывать свойства   теории поля на основе одних только локальных соотношений между переменными,
%требуется вычислять скобки  между локальными функционалами, то есть, интегралами %по конечной или бесконечной области пространства
%от функций, зависящих от  канонических переменных и множителей Лагранжа. %Отметим, что зависимость от множителей Лагранжа и их производных, как правило, является линейной.

In the works cited above the formalism of $\delta$-functions was  freely used, implicitly assuming that all the fields  decay sufficiently rapidly near the boundary so that integration by parts produces no surface terms. However, slowly decaying fields appear in the massless theories, including GR, electrodynamics, and Yang--Mills, and they may give rise to nonvanishing surface integrals at infinity. It is therefore necessary to be accurate in calculating the Poisson brackets between local functionals. These functionals are formed as integrals  of functions depending on canonical variables and Lagrange multipliers
over finite or infinite spatial domains.

 %Для применимости стандартного определения скобок Пуассона, использующего только эйлеровы операторы нулевого порядка, к полям, медленно убывающим на бесконечности, Редже и Тейтельбойм~\cite{RT}  постулировали требование ``дифференцируемости'' функционалов. Таковыми были названы функционалы, вариации которых %при учете граничных условий
 %не содержит поверхностных интегралов%, то есть, линейная по вариациям всех полей $\phi_A$, являющихся каноническими переменными

When fields decay rapidly at infinity, the passage from Poisson brackets between local functions to brackets between local functionals is well understood. It uses variational derivatives, more precisely known as Euler operators of order zero~\cite{Olver}. To retain the standard definition of the Poisson bracket, which uses only Euler operators of order zero, even for fields that decay slowly at infinity, Regge and Teitelboim~\cite{RT} proposed restricting the bracket to so-called ``dif\-fe\-ren\-ti\-able'' functionals. These are functionals whose variations, subject to the boundary conditions, contain no surface integrals and therefore are linear in the variations of all canonical variables:
\begin{equation}
 \delta F\equiv \int \  \delta f\left(\phi_A,
 \frac{\partial\phi_A}{\partial x^i},
 \frac{\partial\phi_A}{\partial x^i\partial x^j},\ldots\right)d^nx=\int  E^0_{\phi_A}(f)\delta\phi_A(x)d^nx,
 \end{equation}
 here $E^0_{\phi_A}$ is the zero order Eulerian operator~\cite{Olver} or the Euler-Lagrange variational derivative in more standard terminology %функционала $F$ по полю $\phi_A(x)$
 $$
 \frac{\delta F}{\delta\phi_A}\equiv E^0_{\phi_A}(f).
 $$

 The standard Poisson bracket 
 \be
\{F,G\}_0=\int  E^0_{\phi_A}(f)I_{AB}E^0_{\phi_B}(g) d^nx,\qquad \{\phi_A(x),\phi_B(y)\}=I_{AB}\delta(x,y),\label{eq:oldbracket}
\ee
  could be applied if a ``non\-dif\-fe\-ren\-ti\-able'' functional could be supplemented by a surface integral that rendered it ``differentiable.'' This approach was successfully used in the analysis of asymptotically flat spacetimes in GR~\cite{RT}.

It was subsequently observed~\cite{Sol85} that, under suitable boundary conditions, when the required surface integrals existed 
for both $F$ and $G$ we could calculate the bracket by means of Eq.~(\ref{eq:oldbracket}). 
The reason is that the variational derivative, defined as the Euler operator of order zero
  $$
 E^0_{\phi_A}(f)=\frac{\partial f}{\partial\phi_A}
 -\frac{\partial}{\partial x^i}
 \frac{\partial f}{\partial\phi_{A,i}
 }+
 \frac{\partial^2}{\partial x^i \partial x^j}\frac{\partial f}{\partial
 \phi_{A,ij}
 }-\ldots
 $$
discards all contributions that take the form of surface integrals, that is, integrals of total divergences.
Later, Brown and Henneaux~\cite{BrownHenn} later showed that the standard Poisson bracket of two ``differentiable'' functionals is itself a ``differentiable'' functional.

An alternative approach to problems involving surface integrals was proposed in article~\cite{SolI}. It modifies the definition of the Poisson bracket between local functionals, without requiring those functionals to be ``dif\-fe\-ren\-ti\-able.'' Variations of ``non\-dif\-fe\-ren\-ti\-able'' functionals contain additional divergence terms, or equivalently, surface integral contributions:
$$
\delta F=  \int  \delta f(\phi_A,
 \phi_{A,i},
 \phi_{A,ij}
  ,\ldots)d^nx
 =
 $$
 $$
 =\int d^nx 
 E^0_{\phi_A}(f)
 \delta\phi_A(x)
 +D_j \left(
 E^{1,j}_{\phi_A}(f)
 \delta\phi_{A,j}
 \right)
 +D_j D_k\left(
 E^{2,j,k}_{\phi_A}(f)\delta\phi_{A,jk}
  \right)
 +\ldots
$$
This expression defines the higher-order Euler operators~\cite{Olver,Aldersley}.
$$
D_j\equiv \frac{\partial}{\partial x^j}+\phi_{A,j}\frac{\partial}{\partial\phi_A}+\phi_{A,ij}\frac{\partial}{\partial\phi_{A,i}}+\ldots
$$
 In~\cite{SolI}, the Poisson bracket was defined for local functionals depending on an arbitrary but finite number of derivatives:
\be
\{F,G\}=\int  D_{J+K}\left(E^J_{\phi_A}(f)I_{AB}E^K_{\phi_B}(g) \right)d^nx,\label{eq:newbracket}
\ee
Here, multi-index notation is used $J=(j_1,\ldots ,j_n)$, 
$$
D_J=(D_1)^{j_1}(D_2)^{j_2}\ldots (D_n)^{j_n},\quad D_{J+K}=D_J D_K,
$$
and ultralocal Poisson brackets with constant matrix $I_{AB}$
$$
\{\phi_A(x),\phi_B(y)\}=I_{AB}\delta(x,y).
$$
It was proved in~\cite{SolI,SolII} that the bracket  (\ref{eq:newbracket}) satisfies the Jacobi identity, including for Poisson structures that are not ultralocal. In general matrix $I_{AB}$ may be differential operator with coefficients depending on fields  $\phi_A(x)$ and their spatial derivatives.

A modification of Eq.~\eqref{eq:newbracket} was proposed by Bering~\cite{Bering}. We have shown~\cite{SolBer} that Bering's bracket is not always invariant in  complicated cases  of %under arbitrary
  field variables transformations. In the present work, however, we consider only local functionals for which the results obtained using Bering's prescription coincide with those obtained using Eq.~\eqref{eq:newbracket}, introduced in~\cite{SolI}.

%Ниже будут рассмотрены примеры применения скобки  к параметризованным теориям поля: скалярному полю, электромагнитному, взаимодействующему с заряженным скалярным и к полю Янга-Миллса с -симметрией.

In this paper, we consider application of the new Poisson bracket (\ref{eq:newbracket}) to parametrized field theories: a scalar field, an electromagnetic field interacting with a charged scalar field, and an $SU(2)$ Yang--Mills field.

%Во всех этих случаях при весьма общих  граничных условиях доказаны соотношения, обеспечивающие интегрируемость гамильтоновой эволюции, то есть, независимость %от пути, иначе говоря,
%от выбора промежуточных гиперповерхностей  в пространстве-времени. %Ранее  Тейтельбоймом~\cite{Teit}, был получен аналогичный результат только при неявном предположении об отсутствии поверхностных членов.
%ограничено локальным подходом, то есть, функциями, а не функционалами.

For all these theories, we establish, under sufficiently general boundary conditions, relations that ensure the integrability of Hamiltonian evolution, that is, its independence of the choice of intermediate hypersurfaces in spacetime. Kucha\u{r} and Teitelboim~\cite{Teit} previously obtained an analogous result under the implicit assumption that surface terms could be neglected.

%При рассмотрении асимптотически плоского пространства достаточно граничных условий, обеспечивающих сходимость интеграла от лагранжевой плотности теории по всему пространству. Для конечных областей требуется, чтобы векторы сдвига были всюду касательны к границе.

For asymptotically flat spacetimes, it is sufficient to impose boundary conditions ensuring convergence of the integral of the theory's Lagrangian density over the entire spatial domain. For finite spatial domains, the shift vectors must be tangent to the boundary everywhere.

\subsection{Notations}
We are working in  $3+1$ spacetime with $(-,+,+,+)$ signature. Greek lowercase indices ran from 0 to 3, whereas Latin from 1 to 3. Partial coordinate derivatives are denoted by comma, like $\phi_{,i}=\partial\phi/\partial x^i$, spacetime covariant derivatives  are denoted by semicolon as  $A^\mu_{\ ;\nu}$, and spatial covariant derivatives by a vertical bar $A^i_{\ |k}$. The time partial derivative are given as a dot, for example, $\dot A^\mu$. As usual the inverse metric is written with upper indices, as follows,
$$
g^{\alpha\beta}g_{\beta\gamma}=\delta^\alpha_\gamma,\qquad \gamma^{ij}\gamma_{jk}=\delta^i_k.
$$

\subsection{Outline}

The evolution of arbitrary local functional can be estimated if  we know the Hamiltonian and the Poisson bracket
$$
\delta_{H_\xi} F=\{F, H_\xi\}.
$$
In parametrized field theories Hamiltonians are constructed as follows
$$
H_\xi=\int \left(N(p+{\cal H})+N^i(p_i+{\cal H}_i) \right)d^3x,
$$
where  $\xi=(N,N^i)$, $N$ and $N^i$ are
 arbitrary lapse and shift functions and
 $$
 C=p+{\cal H}\approx 0,\qquad C_i=p_i+{\cal H}_i\approx 0,
$$
are first class constraints. Then for  two  paths of evolution we have the difference
$$
\left(\delta_{H_\eta}\delta_{H_\xi}-\delta_{H_\xi}\delta_{H_\eta}\right)F=\{\{F,H_\xi\},H_\eta\}-\{\{F,H_\eta\},H_\xi\}
$$
If Jacobi identity is valid for the Poisson brackets then
$$
\{\{F,H_\xi\},H_\eta\}-\{\{F,H_\eta\},H_\xi\}=\{F,\{H_\xi,H_\eta\}\},\label{eq:Jacobi}
$$
and if the Poisson bracket of the two Hamiltonians is the Hamiltonian representing  commutator of the hypersurface deformations
\be
\{H_\xi,H_\eta\}=H_{[\xi,\eta]},\label{eq:closed}
\ee
then path independence of the evolution for functional $F$ is proved.
In more detailed notations we have
$$\xi=(N,\vec N),\qquad \eta=(M,\vec M),\qquad [\xi,\eta]=(L,\vec L),$$ where
$$
L=N^iM_{,i}-M^iN_{,i}.
$$
$$
L^i=\gamma^{ij}(NM_{,j}-MN_{,j})+N^jM^i_{,j}-M^jN^i_{,j}.
$$
The following Sections are devoted to proofs of Eq.~
 (\ref{eq:closed}) based on calculations of modified Poisson brackets~\cite{SolI} and also to  conservation laws for surface integrals of the form
$$
\dot Q=\delta_{H_\xi}Q=\{Q,H_\xi\}=0.
$$
\section{Parametrized field theories}
%\section{Переменные вложения и сопряженные импульсы}
Whereas in the standard Hamiltonian formalism we are working in Minkowskian spacetime and Cauchy data are given on hyperplanes $X^0=const$, Dirac~\cite{Dirac} has created the generally covariant  Hamiltonian approach by introducing four new degrees of freedom. They determine  arbitrary motion of the nonflat spacelike hypersurface in spacetime that my be curved also.  This hypersurface is parametrized by coordinates $x^i$ and defined by equations
$$
X^\mu=e^\mu(x^i),
$$
then the induced metric $$
\gamma_{ij}=g_{\mu\nu}e^\mu_{\ ,i}e^\nu_{\ ,j}
$$
is positive definite.

A unit normal to the hypersurface is defined by equations
$$
n_\mu e^\mu_{\ ,i}=0,\quad n^\nu=g^{\mu\nu}n_\mu,\quad n^\mu n_\mu=-1.
$$
The time parameter $t$ is a number to  numerate the continuous family of spatial hypersurfaces  $X^\mu=e^\mu(t,x^i)$, and the corresponding coordinate lines are to be timelike
$$
 g_{\mu\nu}\dot e^\mu \dot e^\nu<0.
$$
This vector field of time will be denoted as
$$
N^\mu(t,x^i)=\dot e^\mu(t,x^i).
$$
It can be decomposed in the bases defined by hypersurfaces   $(n^\mu,e^\mu_i)$
$$
N^\mu=Nn^\mu+N^i e^\mu_i,\quad N=-N^\mu n_\mu,\quad N^i=N^\mu e_\mu^i.
$$
 $N(t,x^i)$ is called the lapse function  and  $N^i(t,x^k)$ -- the shift vector according to the ADM terminology~\cite{ADM}. Here and below the following notations are used
$$
e^\mu_i=\frac{\partial e^\mu}{\partial x^i}, \quad e_\mu^i=g_{\mu\nu}e^\nu_k\gamma^{ik}.
$$

First, we are to rewrite in $3+1$ representation~\cite{Kuchar} the Lagrangian density of a field given in Minkowskian orthogonal coordinates. It means we are to transform from the Galilean coordinates to curvilinear ones $X^\mu$ and the corresponding metric $g_{\mu\nu}(X^\alpha)$, partial derivatives are to be replaced by covariant ones   $\phi_{A,\mu}\rightarrow \phi_{A;\mu}$, next, we are to change  $X^\mu$ by the system $(t,x^i)$, related to the chosen family of hypersurfaces.
Then volume element  $\sqrt{-g}d^4X$ is replaced by  $N\sqrt{\gamma}dtd^3x$. The metric and the matter field components are decomposed as follows
$$
g^{\mu\nu}=-n^\mu n^\nu+e^\mu_i e^\nu_j\gamma^{ij},\qquad B^\mu=B^\perp n^\mu+B^i e^\mu_i,
$$
where
$$
B^\perp=B_\perp=-B^\mu n_\nu,\qquad B_i=B_\mu e^\mu_i, \qquad B^i=\gamma^{ij}B_j.
$$

There are analogous notations for projections of the covariant derivatives
$$
B_{\mu;\nu}=n_\mu n_\nu B_{\perp;\perp}+n_\mu e_\nu ^iB_{\perp;i}+e_\mu^in_\nu B_{i;\perp}+e_\mu ^ie_\nu^j B_{i;j},
$$
where be definition,
$$
B_{\perp;\perp}=B_{\mu;\nu}n^\mu n^\nu, \quad B_{\perp;i}=-n^\mu e^\nu_i B_{\mu;\nu}\quad B_{i;\perp}=-e^\mu_i n^\nu B_{\mu;\nu} \quad B_{i;j}=B_{\mu;\nu}e^\mu_i e^\nu_j,
$$
For example, for the scalar field we obtain
$$
S=\int {\cal L}d^4X\equiv
\int \left(\frac12 g^{\mu\nu}\partial_\mu\phi\partial_\nu \phi-U(\phi)\right) \sqrt{-g}d^4X\equiv
$$
$$
\equiv \int dt\int  N\sqrt{\gamma}\left(\frac12\phi_{,\perp}\phi_{,\perp}+\frac12\gamma^{ij}\phi_{,i}\phi_{,j} -U(\phi)\right)d^3x.
$$
The time derivatives are defined as follows,
$$
\dot\phi= \phi_{,\mu}\dot e^\mu=\phi_{,\mu}N^\mu,
$$
or
$$
\dot\phi=\phi_{,\mu}(Nn^\mu+N^i e^\mu_i)=-N\phi_{,\perp}+N^i\phi_{,i}.
$$
Next, by determining momenta conjugate to the fields
$$
\pi=\frac{\partial{\cal L}}{\partial \dot\phi},
$$
and by making the Legandre transformation we get the Hamiltonian in the following form
$$
H=\int d^3x\left(\pi\dot\phi-{\cal L}   \right)=\int d^3x \left(N{\cal H}+N^i{\cal H}_i\right),
$$
where
\be
{\cal H}=\frac{\pi^2}{2\sqrt{\gamma}}+\sqrt{\gamma}\left(U(\phi)+\frac12\gamma^{ij}\phi_{,i}\phi_{,j}\right),\qquad {\cal H}_i=\pi\phi_{,i}.\label{eq:Hscalar}
\ee

At last, to get the generally covariant Hamiltonian we are to include the embedding variables $e^\mu$ and their conjugate momenta  $p_\mu$  into the phase space on equal footing with field variables $\phi,\pi$
$$
\{e^\mu(x),p_\nu(y)\}=\delta^\mu_\nu\delta(x,y),
$$
$$
p_\mu=\frac{\partial {\cal L}}{\partial\dot e^\mu}\equiv \frac{\partial}{\partial \dot e^\mu}(\pi\dot\phi -N{\cal H}-N^i{\cal H}_i)=n_\mu{\cal H} -e_\mu^i{\cal H}_i,
$$
It is clear that the primary constraints arises which are given as follows
\begin{equation}
p+{\cal H}=0,\qquad p_i+{\cal H}_i=0,\label{eq:pHconstraints}
\end{equation}
where
\be
p=p_\mu n^\mu,\quad p_i=p_\mu e^\mu_i\quad p_\mu\dot e^\mu+\pi\dot\phi-{\cal L}=0.\label{eq:project}
\ee
 The Legendre transform in variables $e^\mu,p_\mu$
 results in zero Hamiltonian for all parametrized theories. The equations (\ref{eq:pHconstraints}) are called the primary constraints in Dirac's terminology and they are to be included into the total Hamiltonian with arbitrary Lagrange multipliers. Therefore, parametrized field theories have the Hamiltonian of the form
$$
H=\int d^3x \left(N(p+{\cal H})+N^i(p_i+{\cal H}_i)\right),
$$
where  $N,N^i$ are arbitrary multipilers standing at the constraints and providing the freedom in the evolution equations, i.e. the freedom in the choice of hypersurface family.

Treating the spacetime metric as a function of the embedding variables $g_{\mu\nu}(X^\alpha)=g_{\mu\nu}\left(e^\alpha(x^i,\tau)\right)$ we obtain the following formulas~\cite{Sol88}
$$
\{p(x^i),\gamma_{mn}(y^i)\}=2K_{mn}\delta(x^i,y^i),
$$
$$
\{\gamma_{mn}(x^i),p_k(y^i)\}=\gamma_{kn}(x^i)\delta_{,m}(x^i,y^i)+\gamma_{mk}(x^i)\delta_{,n}(x^i-y^i)+\gamma_{mn,k}\delta(x^i,y^i).
$$

%$$ =-\int 2M(N^m_{\ |m}A+N_{m|n}B^{mn}).$$

Dirac's approach for constraint systems requires to check the consistency of constraints with the dynamical equations. For the scalar field we have
\be
\dot\phi=\{\phi,H\},\qquad \dot\pi=\{\pi,H\},\label{eq:scalar1}
\ee
\be
\dot e^\mu=\{e^\mu,H\},\qquad \dot p_\mu=\{p_\mu,H\},\label{eq:scalar2}
\ee
where
$$
\{\phi(x),\pi(y)\}=\delta(x,y),\qquad \{\phi(x),\phi(y)\}=0=\{\pi(x),\pi(y)\}
$$
$$
\{e^\mu(x),p_\nu(y)\}=\delta^\mu_\nu\delta(x,y),\qquad \{e^\mu(x),e^\nu(y)\}=0=\{p_\mu(x),p_\nu(y)\}
$$
The projections of geometric momenta defined by Eqs.~(\ref{eq:project}) fulfil importants Poisson bracket relations
 \begin{align}
\{p(x^i),p(y^i)\}&=
\gamma^{ik}p_k(x)\delta_{,i}(x^i-y^i),\nonumber
\\
\{p_m(y^i),p(x^i)\}&=
p(y^i)\delta_{,i}(y^i-x^i),\nonumber
\\
\{p_k(x^i),p_m(y^i)\}&=
p_m(x^i)\delta_{,k}(x^i-y^i)-p_k(y^i)\delta_{,m}(y^i-x^i),\nonumber
\end{align}
These equatiions are purely geometrical but they dictate the form of algebra to all parametrized field theories
\begin{align}
\{(p+{\cal H})(x^i),(p+{\cal H})(y^i)\}&=
\gamma^{ik}(p_k+{\cal H}_k)(x)\delta_{,i}(x^i-y^i),\nonumber
\\
\{(p_m+{\cal H}_m)(y^i)),(p+{\cal H})(x^i\}&=
(p+{\cal H})(y^i)\delta_{,i}(y^i-x^i),\nonumber
\\
\{(p_k+{\cal H}_k)(x^i),(p_m+{\cal H}_m)(y^i)\}&=
(p_m+{\cal H}_m)(x^i)\delta_{,k}(x^i-y^i)-\nonumber\\
&-(p_k+{\cal H}_k)(y^i)\delta_{,m}(y^i-x^i),\label{eq:algebradelta}
\end{align}

The Hamiltonian densities always contain spatial derivatives of fields and embedding variables  $e^\mu$,  then in their Poisson brackets  (\ref{eq:scalar1}), (\ref{eq:scalar2}) appears not only $\delta$-functions but also their derivatives $\delta_{,i}$
$$
 F=\int f(q^A(x),p_B(x),q^A_{,i}(x),p_{B,i}, q^A_{,ij},\ldots)d^nx
 $$
But the standard procedure of integration by parts of $\delta$-function derivatives is valid only in case
of rapidly vanishing test functions. No boundary integrals should appear in the final results. If so, then we can derive the Hamiltonian equations of motion (\ref{eq:scalar1}), (\ref{eq:scalar2}).

If we suppose that functions  $N(x^j)$, $N^i(x^j)$ become zero with all their derivatives near the boundary then
it is possible to derive the integral form of Eqs.~(\ref{eq:algebradelta}) from the standard definition of Poisson brackets  (\ref{eq:oldbracket}). It looks as follows
\be
\{H(N),H(M)\}=H(\vec L_1),\quad L_1^i=\gamma^{ij}(NM_{,j}-MN_{,j}),\label{eq:1}
\ee
\be
\{H(\vec N),H(M)\}=H(N^iM_{,i}),\label{eq:2}
\ee
\be
\{H(\vec N), H(\vec M)\}=H(\vec L_2),\quad L_2^i=N^jM^i_{,j}-M^jN^i_{,j},\label{eq:3}
\ee
where
\be
H(N)=\int N(p+{\cal H})d^3x,\qquad H(\vec N)=\int N^i(p_i+{\cal H}_i)d^3x.
\label{eq:integrated}
\ee

\section{Surface integrals and new Poisson brackets}
But if we want to allow translations, rotations and boosts at the spatial infinity to be generated by the Hamiltonian for slowly decaying fields, then the Poisson brackets for functionals (\ref{eq:integrated}) should be modified.
%Однако если при медленно убывающих физических полях, подобно случаю кулоновского поля в электродинамике, мы хотим допустить, чтобы гамильтоново описание включало трансляции, повороты и бусты, то %от работы с обобщенными функциями приходится отказаться.
%скобки Пуассона должны быть  определены для функционалов вида  при неубывающих на бесконечности  функциях смещения и сдвига $N,N^i$. %Мы  будем использовать только те функционалы, которые являются интегралами от бесконечно дифференцируемых функций полевых переменных и их производных и будем называть такие функционалы локальными.

A new definition of Poisson brackets was proposed in article~\cite{SolI}. It does not  require any boundary conditions whereas exactly fulfils the Jacobi identity.
%мы предложили новое определение скобки Пуассона для локальных функционалов, которое не накладывает заранее никаких граничных условий и при этом в точности удовлетворяет тождеству Якоби.
This bracket may be written by means of higher Eulerian operators (\ref{eq:newbracket}) or as the trace of Fr\'echet derivatives.
%Поскольку мы намерены учитывать роль граничных членов,
Here we will use the second representation
\be
\{F,G\}=\int d^3x \mbox{Tr}\left(\hat {F'}_{q^A}\hat {G'}_{p_A}-\hat{G'}_{q^A}\hat{F'}_{p_A} \right),\label{eq:tracebracket}
\ee
where $(q^A,p_A)$ are the full set of the canonical variables, so,
\begin{align}
{\rm d}F&={\rm d}\int d^3x f(q^A,p_B,D_Jq^A,D_Ip_B)=\nonumber\\
&=\int d^3x \sum_A\left(
\hat{F'}_{q^A}\delta q^A(x) +\hat{F'}_{p_A}\delta p_A(x)
\right),
\end{align}
where
$$
\hat{F'}_{q^A}=\sum_{I}\frac{\partial f}{\partial q^{A(I)}}
D_I,\qquad \hat{F'}_{p_A}=\sum_{I}\frac{\partial f}{\partial p^{A(I)}}
D_I
$$
 $I,J$ are multi-indices that include all the field derivatives  contained in  $f$ and $g$,  $I=(i_1,\ldots,i_3)$, $J=(j_1,\ldots,j_3)$, and the trace of differential operators  $\hat{F'}_{q}$, $\hat{G'}_{p}$ is defined as follows
\be
\mathrm{Tr}\left(\hat{F'}_{q}\hat{G'}_{p} \right)=\sum_{I,J,A}D_J\left(\frac{\partial f}{\partial q_A^{(I)}}\right)D_I\left(\frac{\partial g}{\partial p_A^{(J)}}\right),\label{eq:trace}
\ee
It was shown in~\cite{SolI} that  formula (\ref{eq:tracebracket}) is equivalent to Eq.~(\ref{eq:newbracket}).
 %определяемые формулой $$ \delta F=\int \delta f d^3x=\int D_J\left(E^J_{q^A}(f)\delta q_A +E^J_{p_A}(f)\delta p_A  \right),$$
In the canonical variables (\ref{eq:newbracket}) is the following
$$
\{F,G\}=\int D_{J+K}\left(E^J_{q^A}(f)E^K_{p_A}(g)-E^J_{q^A}(g)E^K_{p_A}(f) \right)d^3x.
$$

Our purpose here is to prove that the transformation from the local constraint algebra
 (\ref{eq:algebradelta}) to the algebra of local functionals formed by integrals of the constraints with the Lagrange multipliers (\ref{eq:1}), (\ref{eq:2}),  (\ref{eq:3}) is valid in the Poisson brackets (\ref{eq:tracebracket}) even in the case when surface integrals are taken into account.

 Let us first demonstrate calculations of the Poisson brackets  (\ref{eq:tracebracket})  on a simple example. The functionals
 \be
H_1(\vec N)=\int d^3x N^ip_i\equiv \int d^3x N^ip_\alpha e^\alpha_i,\label{eq:H1}
\ee
$$
H_2(N)=\int d^3x Np\equiv \int d^3x Nn^\alpha p_\alpha,
$$
give the following Fr\'echet derivatives
$$
(H_1)'_{e^\alpha}=N^ip_\alpha\nabla_i,
$$
$$
(H_1)'_{p_\alpha}=N^ie^\alpha_i,
$$
$$
(H_2)'_{e^\alpha}=\frac12Npn^\mu n^\nu g_{\mu\nu ,\alpha},
$$
$$
(H_2)'_{p_\alpha}=Nn^\alpha.
$$
%Тогда полученная скобка Пуассона$$H_1(\vec K)=\{H_2(N),H_2(M)\}=\int d^3x \gamma^{ik}(NM_{,k}-MN_{,k})p_\alpha e^\alpha_i$$отличается от предыдущего определения~(\ref{eq:H1}) тем, что $\vec K$ зависит индуцированной на пространственноподобной гиперповерхности   метрики $\gamma_{ij}$, которая в свою очередь  зависит       от канонических переменных $e^\alpha$.

There are no any surface terms in the algebra of these functionals constructed from the projections of momenta
 $p,p_i$ if we use modified Poisson brackets
$$
\{\int Np,\int Mp\}=\int(NM_{,i}-MN_{,i})\gamma^{ik}p_k,
$$
$$
\{\int N^ip_i, \int Mp\}=\int N^iM_{,i}p.
$$
$$
\{\int N^ip_i, \int M^kp_k\}=\int (N^iM^k_{\ ,i}-M^iN^k_{\ ,i})p_k,
$$

In the following Sections we  estimate the corresponding Poisson brackets for the functionals
 $\int N(p+{\cal H})d^3x$, $\int N^i(p_i+{\cal H}_i) d^3x$.  It is important that the first expression contains  quadratic terms in field momenta and  the induced metric depending on embedding variables.

\section{Bering's brackets}
An alternative formula for  Poisson bracket that also takes into account surface integrals has been proposed in the article~\cite{Bering}
\begin{equation}
 \{F,G\}_{Bering}=\Delta_GF-\Delta_FG +\{F,G\}_0,
\end{equation}
where $\{F,G\}_0$ denotes the standard bracket (\ref{eq:oldbracket}), and $\Delta_GF-\Delta_FG$ are corrections having form of surface integrals over the boundary. Let us give the Bering bracket for the case when the local functionals $F,G$ are expressed in canonical variables $q^A(x)$, $p_A(x)$ and a finite number of their spartial derivatives
$$
F=\int f(q^A,D_Jq^A,p_A,D_Kp_A)d^3x,\qquad
G=\int g(q^A,D_Jq^A,p_A,D_Kp_A)d^3x,
$$
where
$$
\{q^A(x),p_B(y)\}=\delta^A_B\delta(x-y),
$$
then
$$
\Delta_GF=\int D_{J>0}\left(E^{J}_{q^A}(f)
E^0_{p_A}(g)-E^{J}_{p_A}(f)
E^0_{q^A}(g)\right)d^3x,
$$
$$
\Delta_FG=\int D_{J>0}\left(E^{J}_{q^A}(g)
E^0_{p_A}(f)-E^{J}_{p_A}(g)
E^0_{q^A}(f)\right)d^3x,
$$
$$
\{F,G\}_0=\int \left(E^0_{q^A}(f)E^0_{p_A}(g)- E^0_{q^A}(g)E^0_{p_A}(f)\right)d^3x.
$$
The reader should mention that in the following we will consider only local functionals that do not depend on the spatial derivatives of canonical momenta  $p_A(x)$, then Bering's bracket is simplified as follows
$$
\Delta_GF-\Delta_FG=\int D_{J>0}\left(E^{J}_{q^A}(f)
E^0_{p_A}(g)-E^{J}_{q^A}(g)
E^0_{p_A}(f)\right)d^3x,
$$
and it may be written in the following form
\begin{equation}
 \{F,G\}_{Bering}=\int D_J\left(E^{J}_{q^A}(f)
E^0_{p_A}(g)-E^{J}_{q^A}(g)
E^0_{p_A}(f)\right)d^3x.
\end{equation}
It is clear that in this case the Bering bracket coincides with the bracket proposed in our work~\cite{SolI}.
Therefore below we use only  formula (\ref{eq:tracebracket}) for the modified Poisson bracket.

\section{The scalar field}
The scalar field is our simplest example of calculation on the base of modified Poisson brackets~\cite{SolI} the generators algebra for parametrized field theories.
The Hamiltonian %according to Eq.~(\ref{eq:Hscalar})
has the following form
$$
H=\int d^3x \left(N(p+{\cal H})+N^i(p_i+{\cal H}_i) \right),
$$
where
$$
{\cal H}=\frac{\pi^2}{2\sqrt{\gamma}}+\sqrt{\gamma}\left(U(\phi)+\frac12\gamma^{ij}\phi_{,i}\phi_{,j}\right),\qquad {\cal H}_i=\pi\phi_{,i}.
$$
To estimate the Poisson brackets we derive the Fr\'echet derivatives
$$
H'_{\phi}=N\sqrt{\gamma}(U'+\gamma^{ij}\phi_{,j}\nabla_i)+N^i\pi\nabla_i,\qquad H'_{\pi}=\frac{N\pi}{\sqrt{\gamma}}+N^i\phi_{,i},
$$
$$
H'_{e^\alpha}=\frac12 Npn^\mu n^\nu g_{\mu\nu,\alpha}+N^ip_\alpha\nabla_i, \qquad H'_{p_\alpha}=Nn^\alpha+N^i e^\alpha_i.
$$
In all the minimally interacting with gravity theories the induced metric $\gamma_{ij}$ appears only in  the Hamiltonian density ${\cal H}$
$$
{\cal H}={\cal H}(\gamma_{mn},q^A,p_A),\qquad {\cal H}_i={\cal H}_i(q^A,p_A ),
$$
and
\be
\frac{\partial{\cal H}}{\partial \gamma_{mn}}=A\gamma^{mn}+B^{mn}.\label{eq:AB}
\ee
Therefore we have the only nonzero Poisson bracket between geometric momenta $p,p_i$ and the field Hamiltonian
$$
\{\int (Np+N^ip_i)d^3x,\int M{\cal H}d^3x\}=\int
(2NK_{mn}-N_{m|n}-N_{n|m})M\frac{\partial{\cal H}}{\partial\gamma_{mn}}=
$$
\be
+\int 2M\left(NKA+NK_{mn}B^{nm}-N^m_{\ |m}A-N_{m|n}B^{mn}\right).\label{eq:AB2}
\ee
In oarticular, for the scalar field we get
$$
A=-\frac{\pi^2}
{4\sqrt{\gamma}}
+\frac12 \sqrt{\gamma}
\left(
U(\phi)+\frac12 \gamma^{ij}\phi_{,i}\phi_{,j} \right),
$$
$$
B^{mn}=-\frac12 \sqrt{\gamma}\phi^{,m}\phi^{,n},
$$
therefore
\be
\{\int N^i(p_i+{\cal H}_i)d^3x, \int M(p+{\cal H})d^3x\}=\int  N^iM_{,i}(p+{\cal H})d^3x+\oint  N^iM\hat{\cal L}dS_i,\label{eq:ascalar1}
\ee
where
$$
\hat{\cal L}=\frac{\pi^2}{2\sqrt{\gamma}}-\sqrt{\gamma}\left(U(\phi)+\frac12 \gamma^{ij}\phi_{,i}\phi_{,j} \right).
$$
Let us use the short notations
$$
H(N)=\int N(p+{\cal H}),\ H(\vec N)=\int N^i(p_i+{\cal H}_i),\ H(N,\vec N)=H(N)+H(\vec N),
$$
then it is easy to check the following relations for the scalar field
\be
\{H(\vec N),H(\vec M)\}=H(\vec L_1),\qquad L^k_1=N^iM^k_{\ \ |i}-M^iN^k_{\ \ |i},\label{eq:ascalar2}
\ee
%\be \{H(\vec N),H(M)\}=H(N^iM_{,i})+\oint N^iM\hat{\cal L}dS_i,\ee
\be
\{H(N),H(M)\}=H(\vec L_2),\qquad L^i_2=\gamma^{ij}(NM_{,j}-MN_{,j}).\label{eq:ascalar3}
\ee
These results can be combined into one equation %(\ref{eq:ascalar1}), (\ref{eq:ascalar2}), (\ref{eq:ascalar3})  в одну формулу, получаем
\be
\{H(N,\vec N),H(M,\vec M)\}=H(L,\vec L)+\oint (N^iM-M^iN)\hat{\cal L}dS_i,\label{eq:new}
\ee
where
$$
L=N^iM_{,i}-M^iN_{,i},\quad L^i%=L^i_1+L^i_2
=\gamma^{ij}(NM_{,j}-MN_{,j})+N^jM^i_{\  |j}-M^jN^i_{\  |j}.
$$
We see that the algebra of Hamiltonian generators is closed when the surface integral in the r.h.s of  (\ref{eq:new}) is zero. This condition is satisfied, for example, in the asymptotically flat space if the Lagrangian density is integrable and lapse and shift functions correspond to Lorentz group transformations.

Let us mention that even for finite domain the surface integral in the r.h.s. of Eq.~(\ref{eq:new}) is zero when shift vectors  $\vec N,\ \vec M$ are tangentional to the boundary.

\section{Electrodynamics with a source}
It is well-known that  minimal interaction of the Maxwell electrodynamics with the charged scalar field is provided by replacing partial derivatives with covariant ones defined by the  abelian connection  $A_\mu$
$$
\partial_\mu\phi \rightarrow D_\mu\phi\equiv (\partial_\mu-iA_\mu)\phi,\qquad \partial_\mu\phi^\star\rightarrow D_\mu\phi^\star\equiv (\partial_\mu+iA_\mu)\phi^\star.
$$
Then the generally covariant Lagrangian has the following form
$$
{\cal L}=-\sqrt{-g}g^{\mu\nu}D_\mu\phi D_\nu \phi^\star-\frac14\sqrt{-g}g^{\mu\alpha}g^{\nu\beta}F_{\mu\nu}F_{\alpha\beta},
$$
and variating the action over $A_\mu$ we obtain equations of motion
$$
F^{\mu\nu}_{\ \ ,\nu}=j^\mu, \qquad j^\mu= i(\phi D^\mu\phi^\star-\phi^\star D^\mu\phi).
$$
In due turn by varying  $\phi,\phi^\star$ we get
$$
g^{\mu\nu}D_\mu D_\nu \phi=0,\qquad
g^{\mu\nu}D_\mu D_\nu \phi^\star=0
$$

Hamiltonian of this system of interacting fields is as follows
$$
\mathrm{H}(N,\vec N,A_0)=H(N)+H(\vec N)+{\cal G}(A_0),
$$
where
$$
H(N)=\int d^3x N(p+{\cal H}),\qquad
H(\vec N)=\int d^3x N^i(p_i+{\cal H}_i),
$$
$$
{\cal H}=\frac{1}{2\sqrt{\gamma}}\gamma_{ij}\pi^i\pi^j+\frac14\sqrt{\gamma}\gamma^{ij}\gamma^{mn}F_{im}F_{jn}+\frac{
\pi_\phi
\pi_{\phi^\star}
}
{
\sqrt{\gamma}
}
+\sqrt{\gamma}
\gamma^{ij}
D_i\phi
D_j\phi^\star,
$$
$$
{\cal H}_i=F_{im}\pi^m+\pi_\phi D_i\phi+
\pi_{\phi\star}D_i{\phi^\star},
$$
%$$
%{\cal G}=
%G(A_0)=\int d^3x \left(i\left(
%\phi\pi_\phi-\phi^\star\pi_{\phi^\star}
%\right)A_0- A_{0,i}\pi^i\right)\equiv \int d^3x A_0(\pi^i_{,i}+i\left(
%\phi\pi_\phi-\phi^\star\pi_{\phi^\star}
%\right)-\oint A_0\pi^i dS_i,
%$$
$$
{\cal G}(A_0)=\int d^3x \left(A_0
j^0+A_{0,i}\pi^i
\right)
\equiv \int d^3x A_0(-\nabla_i\pi^i+j^0
)-\oint A_0\pi^i dS_i.
$$
In fact,  $A_0$ plays the role of Lagrange multiplier standing at the constraint
$$
j^0-\nabla_i\pi^i=0,
$$
where
$$
j^0=i(\phi\pi_\phi-\phi^\star\pi_{\phi^\star}), \qquad
j^i=i\sqrt{\gamma}\gamma^{ij}(\phi D_j\phi^\star-\phi^\star D_j\phi).
$$
therefore $A_0$ is very different from $A_i$ and analogous to $N,N^i$, so we can replace  $A_0$ by a new parameter $\lambda$
\be
{\cal G}(\lambda)=
\int d^3x \lambda\left(j^0
%i\left(\phi\pi_\phi-\phi^\star\pi_{\phi^\star}\right)
- \nabla_i\pi^i\right)+\oint \lambda\pi^idS_i\equiv
\int d^3x \left(\lambda j^0+\pi^i\nabla_i\lambda\right).\label{eq:Gcalibr}
\ee

It is important that here a nonzero surface integral appears in the Hamiltonian. Simultaneously
the spatial derivatives of momenta disappears from the Hamiltonian, and this simplifies calculations of the Poisson brackets.

The Fr\'echet derivatives of Hamiltonian are the following
$$
H'_\phi= N\sqrt{\gamma}D^i\phi^\star D_i+N^i\pi_\phi D_i,
\qquad
H'_{\phi^\star}=N\sqrt{\gamma}D^i\phi D_i+N^i\pi_{\phi^\star} D_i,
$$
$$
H'_{\pi_\phi}= \frac{N\pi_{\phi^\star}}{\sqrt{\gamma}}+N^iD_i\phi,
\qquad
H'_{\pi_{\phi^\star}}=\frac{N\pi_\phi}{\sqrt{\gamma}}+N^iD_i\phi^\star,
$$
$$
H'_{A_i}= \left(N\sqrt{\gamma}F^{ji}+N^j\pi^i-N^i\pi^j \right)\nabla_j -Nj^i-N^i j^0,
\qquad
H'_{\pi^i}=\frac{N\pi_i}{\sqrt{\gamma}}+N^jF_{ji},
$$
$$
{\cal G}'_\phi=+i\nu\pi_\phi, \qquad {\cal G}'_{\phi^\star}=-i\nu\pi_{\phi^\star},
$$
$$
{\cal G}'_{\pi_\phi}=+i\nu\phi \qquad {\cal G}'_{\pi_{\phi^\star}}=-i\nu\phi^\star
$$
$$
{\cal G}'_{A_i}=0, \qquad {\cal G}'_{\pi^i}=\nu_{,i}.
$$
For derivation of the Poisson brackets
$$
\{\int d^3x Np,\int d^3x M{\cal H}\}, \qquad \{\int d^3x N^ip_i,\int d^3x M{\cal H}\},
$$
we use Eqs.~(\ref{eq:AB}), (\ref{eq:AB2}),%(\ref{eq:embed3})
where
$$
\frac{\partial{\cal H}}{\gamma_{ij}}=\left(A\gamma^{ij}+B^{ij} \right),
$$
$$
A=-\frac{1}{2\sqrt{\gamma}}\left(\pi_\phi\pi_{\phi^\star}+\frac12\pi^2 \right)+\frac{\sqrt{\gamma}}{2}\left(\frac14F^2+D^i\phi D_i\phi^\star \right),
$$
$$
B^{ij}=\frac{\pi^i\pi^j}{2\sqrt{\gamma}}-\sqrt{\gamma}D^i\phi D^j\phi^\star+\frac{\sqrt{\gamma}}{2}(F^2)^{ij}.
$$
Then we get
$$
\{H(N),H(M)\}=H(\gamma^{ij}(NM_{,j}-MN_{,j})),
$$
\be
\{H(\vec{N}),H(\vec{M})\}=H([\vec N,\vec M])+{\cal G}(N^iM^j F_{ij}),\label{eq:nondiff}
\ee
\be
\{H(\vec{N},H(M))\}=H(I)+{\cal G}(\psi)+\oint N^iM\hat{\cal L}dS_i,\label{eq:shiftlapse}
\ee
where
$$
\hat{\cal L}=\frac{\pi^2}{2\sqrt{\gamma}}-\frac{\sqrt{\gamma}}{4}F^2-\sqrt{\gamma}
\gamma^{ij}
D_i\phi
D_j\phi^\star,
$$
$$
L_1^i=\gamma^{ij}(NM_{,j}-MN_{,j}).
$$
$$
L_2^k=N^iM^k_{\ ,i}-M^iN^k_{\ , i},
$$
$$
I=N^iM_{,i},\qquad \psi=-\frac{\pi_iN^iM}{\sqrt{\gamma}}
$$
$$
\lambda=N^iM^kF_{ik},
$$
$$
\{H(N),{\cal G}(\mu)\}=0,
$$
$$
\{H(\vec{N}),{\cal G}(\mu)\}=0,
$$
\be
\{{\cal G}(\nu),{\cal G}(\mu)\}=0.\label{eq:Abel}
\ee
As a result the algebra of Hamiltonians that generate both hypersurface deformations and gauge transformations has a following form
\be
\{H(N,N^i,\nu),H(M,M^j,\mu)\}=
H(L,L^k,\lambda)+\oint (N^iM-M^iN)\hat{\cal L}dS_i,\label{eq:Maxwell}
\ee
where
$$
\hat{\cal L}=\frac{\pi^2}{2\sqrt{\gamma}}-\frac{\sqrt{\gamma}}{4}F^2-\sqrt{\gamma}
\gamma^{ij}
D_i\phi
D_j\phi^\star,
$$
$$
L=N^iM_{,i}-M^iN_{,i},
$$
$$
L^k=N^iM^k_{,i}-M^iN^k_{,i}+\gamma^{k\ell}(NM_{,\ell}-MN_{,\ell}),
$$
\be
\lambda=\frac{\pi_i}{\sqrt{\gamma}}(NM^i-MN^i)+F_{ij}(N^iM^j-M^iN^j).\label{eq:lambda}
\ee
With the standard boundary conditions in the asymptotically flat space (or in the flat spacetime)
$$
\pi^i=O^-(\frac{1}{r^2})=F_{ij},\qquad \hat{\cal L}=O^+(\frac{1}{r^4}),
$$
the surface integral appearing in the r.h.s. of Eq.~(\ref{eq:Maxwell}) is zero for the lapse and shift parameters corresponding to the BMS transformations~\cite{BMS}
\be
N=A_kx^k+O^+(1),\quad N^i=B^i_{\ \ k}x^k+O^+(1),\label{eq:NNi_bc}
\ee
with analogous conditions for $M,M^i$.

The gauge parameter in Eq.~(\ref{eq:lambda})has asymptotics
$$
\lambda=O^-(1),
$$
and does not contribute to the surface integral.
We see that Eq.~(\ref{eq:Maxwell}) can be treated as a conservation law of the surface integral
\be
Q(\nu)=\oint \nu \pi^i dS_i,
\ee
because
$$
\dot Q(\nu)=\{Q(\nu),H(M,M^i,\mu)\}=0.
$$
If $\nu=1$ we get a conservation of the total electric charge and  if $\nu(\theta,\phi))=O^+(1)$ we have the conservation of angular dependent charge~\cite{Strominger,HTMax,HTEinMax}.

\subsection{The generator of 3-diffeomorphisms}
It is easy to see that $H(\vec N)$ accompanied by   ${\cal G}(\lambda)$,
$$
H(\vec N)+{\cal G}(\lambda)=\int N^i(p_i+{\cal H}_i)d^3x +\int (\lambda j^0 +\lambda_{,i}\pi^i)d^3x,
$$
generates the following transformations of canonical variables
$$
\delta A_i=\{A_i,H(\vec N)\}=N^mA_{i|m}+N^m_{\ \ |i}+(\lambda-N^mA_m)_{,i},
$$
$$
\delta\pi^i=\{\pi^i,H(\vec N)\}=(N^m\pi^i)_{\ |m} -N^i_{\ |m}\pi^m+N^i(j^0-\pi^m_{\ |m}),
$$
$$
\delta\phi=\{\phi,H(\vec N)\}=N^i\phi_{,i}+i\phi(\lambda-N^iA_i),
$$
$$
\delta\phi^\star=\{\phi^\star,H(\vec N)\}=N^i\phi^\star_{,i} -i\phi^\star(\lambda -N^iA_i),
$$
$$
\delta\pi_\phi=\{\pi_\phi,H(\vec N)\}=(N^i\pi_\phi)_{,i}-i\pi_\phi(\lambda-N^iA_i),
$$
$$
\delta\pi_{{\phi}^\star}=\{\pi_{{\phi}^\star},H(\vec N)\}=(N^i\pi_{\phi^\star})_{,i}+i\pi_{\phi^\star}(\lambda-N^iA_i),
$$
and therefore it is not equal to a sum of gauge and 3-diffeomorhism generators. Evidently the role of the last one should be played by the following   combination
\be
\hat H(\vec N)=H(\vec N)+{\cal G}(N^iA_i).\label{eq:revised}
\ee
If we calculate the Poisson bracket of these revised generators (\ref{eq:revised}) we get instead of Eq.~(\ref{eq:nondiff}) the expected result
$$
\{\hat H(\vec N),\hat H(\vec M)\}=\hat H([\vec N,\vec M]).
$$
Eq.~(\ref{eq:shiftlapse}) then is replaced by the simpler one
$$
\{\hat H(\vec{N},H(M))\}=H(N^iM_{,i})+\oint N^iM\hat{\cal L}dS_i.
$$
Then we obtain the following algebra for generators of the hypersurface deformations
\be
\{H(N)+\hat H(\vec N),H(M)+\hat H(\vec M)\}=H(L)+\hat H(\vec L)+
\oint (N^iM-M^iN)\hat{\cal L}dS_i,\label{eq:emalgebra}
\ee
where
\begin{align}
L&=N^iM_{,i}-M^iN_{,i},\nonumber\\
L^i&=[\vec N,\vec M]^i+\gamma^{ij}(NM_{,j}-MN_{,j}),\label{eq:lapseshiftalgebra}
\end{align}
$$
\hat{\cal L}=\hat{\cal L}=\frac{\pi^2}{2\sqrt{\gamma}}-\frac{\sqrt{\gamma}}{4}F^2-\sqrt{\gamma}
\gamma^{ij}
D_i\phi
D_j\phi^\star.
$$
If consider the gauge generator
$$
{\cal G}(\lambda)=\int (J^0\lambda+\lambda_{,i}\pi^i)d^3x,
$$
we get the following Poisson bracket relation
$$
\{{\cal G}(\lambda),H(M)+\hat H(\vec M)+{\cal G}(\mu)\}={\cal G}(-M^i\lambda_{,i}),
$$
given Eq.~(\ref{eq:Abel})

\subsection{Boundary conditions and conservation laws}
Let us consider boundary conditions sufficient for closing  algebra of electrodynamic Hamiltonians. In other words the surface integral appearing in Eq.(\ref{eq:emalgebra}) should be zero. In the case of finite domain it is necessary to have
$$
(N^iM-M^iN)n_i=0,
$$
and the most natural solution is to require that normal components  of shift vectors should be zero
$$
n_iN^i=n_iM^i=0.
$$
It is a sufficient condition for  path independence of the evolution.

If we consider an infinite space, for example,  asymptotically flat one with boundary conditions~\cite{RT}
\be
\gamma_{ij}=\delta_{ij}+O^+(\frac{1}{r})+O^-(\frac{1}{r^2}),\label{eq:metric_bc}
\ee
and
$$
A_i=O^+(\frac{1}{r})+O^-(\frac{1}{r^2}),\quad
\pi^i=O^-(\frac{1}{r^2})+O^+(\frac{1}{r^3}),
$$
$$
\phi=O^+(\frac{1}{r})+O^-(\frac{1}{r^2})=\phi^\star,\quad \pi_\phi=O^-(\frac{1}{r^2})+O^+(\frac{1}{r^3})=\pi_{\phi^\star},
$$
then we have for the Lagrangian density
$$
\hat{\cal L}=O^+(\frac{1}{r^4})+O^-(\frac{1}{r^5}).
$$
And it is sufficient to admit %Тогда для обращения в ноль поверхностного интеграла в формуле (\ref{eq:emalgebra}) достаточно условия
$$
(N^iM-M^iN)n_i=O^-(r^2)+O^+(r).
$$
This condition is valid when lapse and shift fulfil BMS asymptotics Eq.~(\ref{eq:NNi_bc}).

%Эти условия вместе с уравнениями (\ref{eq:lapseshiftalgebra}) означают реализацию алгебры группы BMS-преобразований.

%\subsection{Законы сохранения}
The charge conservation law is given by the following equation
$$
\dot Q=\{{\cal G}(1), H(N,\vec N)\}=0,
$$
because
$$
{\cal G}(1)=\int  (j^0-\pi^i_{\ |i})d^3x+\oint  \pi^idS_i\approx \oint  \pi^idS_i\approx \int  j^0d^3x.
$$

Next let us consider conditions for conservation of surface integral
$$
Q(\lambda)=\oint \lambda(\theta,\phi) \pi^idS_i,
$$
when $\lambda(\theta,\phi)$ is asymptotically angle dependent. For conservation of $Q(\lambda)$ it is necessary to get
$$
\oint N^j\lambda_{,j}\pi^in_idS=0.
$$
where
$$
\lambda=O^+(1), \quad \pi^in_i=O^+(\frac{1}{r^2})+O^-(\frac{1}{r^3}).
$$
Then we need the following boundary conditions for $N^j$
$$
N^j=O^+(1)+O^-(r^{1-\varepsilon}), \qquad \varepsilon>0,
$$
that is $N^j$ should be a supertranslation.

\section{Yang-Mills field for $SU(2)$ group}

The Lagrangian of Yang-Mills field is very similar to the Maxwell one
$$
{\cal L}=-\frac14\sqrt{-g}g^{\mu\alpha}g^{\nu\beta}F^a_{\mu\nu}F_{\alpha\beta}^a
$$
but the covariant derivative has another form
$$
D^{ac}_{\mu}\phi^b=\left(\delta^{ac}\nabla_\mu +\varepsilon^{abc}A^b_\mu\right) \phi^c,
$$
the curvature tensor is defined through commutator
$$
(D^{ab}_\mu D^{bc}_\nu-D^{ab}_\nu D^{bc}_\mu)\phi^c=\varepsilon^{abc}F^b_{\mu\nu}\phi^c,
$$
and has the following form
$$
F^a_{\mu\nu}=\nabla_\mu A_\nu^a - \nabla_\nu A_\mu^a+\varepsilon^{abc}A^b_\mu A^c_\nu.
$$
%но может быть знаки перед $\varepsilon^{abc}$ должны быть одинаковы.
By determining the momenta conjugate to the field potentials $A^a_\mu$
$$
\pi^{a\mu}=\frac{\partial{\cal L}}{\partial F^a_{0\mu}}\frac{\partial F^a_{0\mu}}{\partial A^a_{\mu,0}}.
$$
we obtain
$$
\pi^{ai}=\frac{\sqrt{\gamma}}{N}\left(\gamma^{ij}F^a_{0j}+N^jF^{ai}_{\ \ j} \right),\qquad \pi^{a0}=0.
$$
Next we express the velocities by means of formulas
$$
F^a_{0i}=\frac{N\pi^{ai}}{\sqrt{\gamma}}-N^jF^a_{ij},
$$
$$
A^a_{i,0}=\frac{N\pi^a_i}{\sqrt{\gamma}}-N^jF^a_{ij}-A^a_{0,i}-\varepsilon^{abc}A^b_0A^c_i.
$$
For the Legandre transform we first calculate the following expression
$$
\pi^{ai}A^a_{i,0}=N\frac{\gamma^{ij}\pi^a_i\pi^a_j}{\sqrt{\gamma}}-N^j\pi^{ai}F^a_{ij}-A^a_0D_i\pi^{ai}+(\pi^{ai}A^a_0)_{,i}.
$$
We can replace variable $A_0^a$ by $A^a_\perp$ taking into account a definition of time derivative over $t$ which parametrize hypersurfaces
$$
 A^a_0=A^a_\mu \dot e^\mu=A_\mu(Nn^\mu+N^ie^\mu_i)=-NA^a_\perp +N^iA^a_i,
$$
and obtain
$$
\pi^{ai}=-\frac{\partial {\cal L}}{\partial \dot A^a_i}=-\sqrt{\gamma}\gamma^{ik}F_{\perp k}.
$$
Then we have
$$
\pi^{ai}\dot A^a_i=N\left(\frac{\gamma^{ij}\pi_i^a\pi^a_j}{\sqrt{\gamma}}+\varepsilon^{abc}\pi^{ai}A^b_\perp A^c_i +A^a_\perp\pi^{ai}_{\ \ |i}\right)+N^j(-A^a_j\pi^{ai})_{|i}+\left((N^jA^a_j-NA^a_\perp)\pi^{ai}\right)_{|i},
$$
or
$$
\pi^{ai}\dot A^a_i=N\frac{\gamma^{ij}\pi_i^a\pi^a_j}{\sqrt{\gamma}}
+N^j\pi^{ai}F^a_{ji}-\lambda^a D_i\pi^{ai}+\left(\lambda^a\pi^{ai} \right)_{|i},
$$
where
$$
\lambda^a=N^jA^a_j-NA^a_\perp.
$$
Now the Lagrangian density written through $3+1$-variables has the following form
$$
{\cal L}=N\sqrt{\gamma}\left(\frac12\gamma^{ij}F_{\perp i}F_{\perp j}-\frac14\gamma^{ij}\gamma^{k\ell}F_{ik}F_{j\ell}
\right).
$$
The Legandre transformation leads to result
$$
\pi^{ai}\dot A^a_i-{\cal L}=N\left(\frac{\gamma^{ij}\pi_i^a\pi^a_j}{2\sqrt{\gamma}} +\frac{\sqrt{\gamma}}{4}\gamma^{ij}\gamma^{mn}F^a_{im}F^a_{jn} \right)+N^j\pi^{ai}F^a_{ji}-\lambda^aD_i\pi^{ai}+\left(\lambda^a\pi^{ai} \right)_{|i},
$$
and Hamiltonian is as follows
$$
H=\int d^3x \left(
N{\cal H}+N^j{\cal H}_j \right) +{\cal G}(\lambda^a),
$$
where
$$
{\cal H}=\frac{\gamma^{ij}\pi_i^a\pi^a_j}{2\sqrt{\gamma}} +\frac{\sqrt{\gamma}}{4}\gamma^{ij}\gamma^{mn}F^a_{im}F^a_{jn},
$$
$$
{\cal H}_j=\pi^{ai}F^a_{ji},
$$
$$
{\cal G}(\lambda^a)=-\int d^3x \lambda^aD_i\pi^{ai}+\oint \lambda^a\pi^{ai} dS_i\equiv \int d^3x \pi^{ai}D_i\lambda^a.
$$
Now we can derive the Fr\'echet derivatives in canonical variables $(A^a_i,\pi^{ia})$
$$
H'_{A^a_i}=\left(N\sqrt{\gamma}F^{cji}+N^j\pi^{ci}-N^i\pi^{cj}\right)\left(\delta^{ac}\nabla_j-\varepsilon^{abc}A^b_j\right)
 -\varepsilon^{abc}\pi^{bi}\lambda^c,
$$
$$
H'_{\pi^{ia}}=\frac{N}{\sqrt{\gamma}}\pi_{ai}+N^jF^a_{ji}+D_i\lambda^a.
$$
Then the Poisson brackets have the following form
$$
\{{\cal G}(\alpha),{\cal G}(\beta)\}={\cal G}(\lambda), \qquad \lambda^a=-\varepsilon^{abc}\alpha^b\beta^c,
$$
$$
\{H(N),H(M)\}=H(\vec K),\qquad K^i=\gamma^{ij}(NM_{,j}-MN_{,j}),
$$
$$
\{H(\vec N),H(\vec M)\}=H(\vec L)+{\cal G}(\lambda^a),
$$
$$
L^j=N^i\nabla_i M^j-M^i\nabla_i N^j, \qquad \lambda^a=N^iM^jF^a_{ij}.
$$
$$
\{H(N),{\cal G}(\lambda^a)\}=0,
$$
$$
\{H(\vec N),{\cal G}(\lambda^a)\}=0,
$$
There is only one nontrivial bracket
$$
\{
\int N^i(p_i+{\cal H}_i),\int M{\cal H}\}
=H(L)+{\cal G}(\mu)+\oint N^jM\hat{\cal L}dS_j,
$$
where
$$
L=N^iM_{,i},\qquad \mu^a=-\frac{N^iM\pi_{ai}}{\sqrt{\gamma}},
$$
$$
\hat{\cal L}=\frac{\pi^{ai}\pi_{ai}}{2\sqrt{\gamma}}-\frac{\sqrt{\gamma}}{4}F^{aik}F_{aik},
$$

The total Hamiltonian generating  both hypersurface deformations and gauge transformations is the following
$$
\{H(N,\vec N,\alpha),H(M, \vec M , \beta)\}=H(L,\vec L, \lambda)+\oint\left(N^iM-M^iN  \right)\hat{\cal L}dS_i,
$$
where
$$
L=N^iM_{,i}-M^iN_{,i},
$$
$$
L^i=N^j\nabla_j M^i-M^j\nabla_j N^i+\gamma^{ij}(NM_{,j}-MN_{,j} ),
$$
$$
\lambda^a =-\varepsilon^{abc}\alpha^b\beta^c+N^iM^jF^a_{ij}-(N^iM-M^iN)\frac{\pi_{ai}}{\sqrt{\gamma}}.
$$

\subsection{The generator of 3-diffeomophisms }
In analogy with the Maxwell theory formula for the generator of diffeomorphisms is as follows
\be
\hat H(\vec N)=H(\vec N)+{\cal G}(N^jA^a_j),\label{eq:YMdiff}
\ee
where
$$
{\cal G}(N^jA^a_j)=\int d^3x{\cal D}^{ac}_i(N^jA^c_j)\pi^{ai}=
$$
$$
=-\int d^3x (N^jA^a_j){\cal D}_i^{ac}\pi^{ci}+\oint N^jA^a_j\pi^{ai}dS_i.
$$
Then Fr\'echet derivatives are
$$
\hat H'_{A^a_i}=N^j\pi^{ai}\nabla_j+N^i_{\ |j}\pi^{aj},
$$
$$
\hat H'_{\pi^{ia}}=N^j\nabla_jA^a_i+N^j_{\ |i }A^a_j,
$$
and Poisson bracket calculations give the following results
$$
\{\hat H(\vec N),\hat H(\vec M)\}=\hat H([\vec N , \vec M]),
$$
$$
\{\hat H(\vec N),\hat H(M)\}=\hat H(N^iM_{,i})+\oint N^iM\hat{\cal L}dS_i,
$$
thus proving the correctness of Eq.~(\ref{eq:YMdiff}).

Then for the total Hamiltonians we obtain the correct algebra
\be
\{H(N,\vec N,\alpha),H(M, \vec M , \beta)\}=H(L,\vec L, \lambda)+\oint\left(N^iM-M^iN  \right)\hat{\cal L}dS_i,\label{eq:YMalgebra}
\ee
where
$$
L=N^iM_{,i}-M^iN_{,i},
$$
$$
L^i=N^j\nabla_j M^i-M^j\nabla_j N^i+\gamma^{ij}(NM_{,j}-MN_{,j} ),
$$
$$
\lambda^a =-\varepsilon^{abc}\alpha^b\beta^c+N^i\beta^a_{,i}-M^i\alpha^a_{,i}.
$$

\subsection{Boundary conditions and conservation laws}
In the asymptotically flat spacetime with the standard boundary conditions  ~(\ref{eq:NNi_bc}),(\ref{eq:metric_bc}),  the Lagrangian density has asymptotic behaviour  $O^+(1/r^4)$,  the superficial surface integral dissappears from~(\ref{eq:YMalgebra}), and algebra of Hamiltonians is closed. This is proving the path independence of  Hamiltonian evolution.

The nonzero surface integral is a part of the generator of gauge transformations
$$
\oint \lambda^a \pi^{ai}dS_i\approx {\cal G}(\lambda^a),\quad \lambda^a=O^+(1),
$$
 it is transformed under  asymptotic rotations
$$
N^i=\omega^i_{\ \ k}x^k,\qquad \omega^i_{\ \ k}=-\omega_k^{\ \ i},
$$
and it is conserved under supertranslations. The asymptotic gauge transformations realize the algebra of $SU(2)$ group
$$
\lambda^a=-\varepsilon^{abc}\alpha^b\beta^c.
$$

\section{Conclusions}
The main purpose of this work was to apply the Poisson brackets modified by surface contributions~\cite{SolI,Bering,SolII} to  problems where nonzero surface integrals can appear because of  slowly decaying fields. %at infinity.
These brackets previously were discussed and applied in different publications~\cite{Dickey1999,Getzler2002,Getzler2019,Getzler2021,Pais,Giri}

More generally, the problem is to translate  theorems of classical Hamiltonian mechanics to field theory. The first step in this direction was made  by Dirac~\cite{Dirac1927} with his invention of $\delta$-function that inspired a new branch of mathematics ---  theory of distributions.
The Hamiltonian formalism incorporating gauge and coordinate invariance is also based on Dirac's works. They opened a huge field of activities for theoretical physicists and  mathematicians. Evidently mechanics is free from  problems like boundary conditions, convergence or divergence of  volume and surface integrals etc. Not to mention quantum field theory, even for the classical functionals we are to look for new definition of  variational derivative and Poisson brackets, for new proofs of the Jacobi identity.

Here we  used the modified Poisson bracket to study the parametrized  theories of scalar, electromagnetic and   $SU(2)$ Yang-Mills fields. Our approach is different from the well-known %Regge-Teitelboim
method~\cite{RT}, see also~\cite{BrownHenn}. The main criterion  proposed by Regge and Teitelboim is ``differentiability'' of functionals. A functional is called ``differentiable'' if its variation does not contain surface contributions or divergences. But a ``non-differentiable'' functional has its chance to become a ``differentiable''  by adding to it some surface integral. Nevertheless in  mathematical literature, see for example~\cite{Olver,Aldersley}, ``non-differentiable'' functionals are admitted and their variations are allowed to contain contributions in the form of divergences. These contributions are formalized as higher Euler operators whereas the standard variational derivative is called the Euler operator of zero order.  In this article we use a definition of Poisson bracket~\cite{SolI} which include the full set of Euler operators. This method is applicable to all local functionals and guarantees exact fulfilment of the Jacobi identity.

The nonzero transformations at infinity not violating  boundary conditions for the  asymptotically flat space belong to the Poincar\'e or BMS~\cite{BMS,Strominger} group, i.e. they are boosts, rotations and translations or supertranslations. The calculations demonstrated in this work show that the Hamiltonians generating these transformations form a group that preserves  boundary conditions.

The generators of gauge transformations having asymptotics  $O^+(1)$ at infinity %in the Maxwell electrodynamics and in Yang-Mills theory
differ from constraints %with Lagrange multipilers
by surface integrals.
If their angle dependence is even it gives conservation laws whereas the odd dependence does not contribute to surface integrals and corresponds to proper gauge transformations.
%over the boundary. These boundary integrals are nonzero in general case and lead to conservation laws. The well-known example is  charge conservation law connected with global gauge transformations.  But now it is known that other conserved quantities may be related to nondecaying gauge transformations that are even functions of angles at the spatial infinity.
The same asymptotics $O^+(1)$ have su\-per\-trans\-la\-tions.
The Hamiltonians generating su\-per\-trans\-la\-tions commute with gauge generators %with the same asymptotics
therefore we obtain conservation laws~\cite{Strominger}.

Here we have not considered the structure of symplectic forms of  gauge theories and so our boundary conditions are weaker than those taken in Refs.~\cite{HTMax,HTEinMax}. We postpone this for future work.

\end{document}